\documentclass[11pt,a4paper]{article}

\usepackage{amsmath}
\usepackage{graphicx}
\usepackage{subcaption}  % panels (a), (b) in one figure
\usepackage{booktabs}
\usepackage{xcolor}
\usepackage{tikz}
\usetikzlibrary{positioning,arrows.meta,fit,backgrounds}
\usepackage{cite}       % sorts and compresses citation numbers, e.g. [1-7]
\usepackage{indentfirst}  % indent the first paragraph after a heading as well
\usepackage{hyperref}

\title{An LLM Agentic Workflow for Building Martini 3 Coarse-Grained Models of Small and Drug-Like Molecules}
\author{Hao Jiang}
\date{\today}

\begin{document}

\maketitle

\begin{abstract}
    Parameterization of a coarse-grained molecular model, for example with the Martini 3 force field, requires two chemistry decisions: grouping atoms into beads and assigning each bead an interaction type. Both tasks often rely on the judgment of an experienced computational chemist. Here, an agentic workflow is developed in which large language model (LLM) agents make these chemistry decisions, as a chemist would: they choose among candidate mappings proposed from published Martini 3 models and assign bead types from the evidence of those models following the Martini 3 guidelines. A deterministic harness is designed to supply mapping and typing evidence to the LLM agents and to fit the bonded parameters to reference structures from all-atom simulation trajectories. The workflow is tested on small and drug-like molecules, and the agents, bounded by the harness, are found to reliably produce topologies for molecules with up to 40 heavy atoms. Different LLMs, and repeated runs of the same LLM, yield the same mapping for nearly all molecules tested and the same bead type for about 93\% of the beads. At a cost of about one to three cents per molecule, the workflow offers a practical route to build Martini 3 models for small and drug-like molecules.
\end{abstract}

% =====================================================================================================================
\section{Introduction}

Facing the challenge of limited time and length scales that can be reached by atomistic molecular dynamics (MD) simulation, the molecular modeling field has seen great advances in the development of coarse-grained (CG) molecular models. Arguably, the most widely used coarse-grained force field is the Martini 3 model \cite{souza2021martini3}. The parameterization of a Martini 3 CG model for a molecule typically involves mapping, where 2 to 4 heavy atoms are grouped into a bead, and typing, where each bead is assigned a nonbonded interaction type, followed by the derivation of intramolecular bonded interaction parameters between beads, which is typically done by inverse Boltzmann fitting of bonded parameters to an ensemble of conformations from an atomistic MD simulation trajectory~\cite{souza2021martini3, tschop1998boltzmann}. The mapping and typing processes generally require the judgment of a chemist, who would typically rely on reference publications \cite{m3bible, souza2021martini3, alessandri2022smallmolecules, grunewald2022carbohydrates, vainikka2021des, grunewald2023thesis, kjolbye2024lnp} and/or prior published models \cite{alessandri2022smallmolecules}, and for a complex drug-like molecule, chemists may arrive at different mapping and typing choices that are all, to some extent, chemically reasonable. After mapping and typing, the bonded parameter derivation is also a tedious process that requires setting up an atomistic reference simulation, and one may have to redo the mapping if the CG conformations cannot satisfactorily describe the all-atom conformations. 

With these challenges, there has been significant development of methods and codes to streamline the parameterization of Martini CG models. One of these efforts is Auto-Martini and its Martini 3 successor, Auto-MartiniM3, which map and type a small organic molecule starting from its chemical structure alone \cite{bereau2015automartini, szczuka2026automartinim3}. Auto-MartiniM3 takes a SMILES string as the only input, assigns bead types from the octanol/water partitioning of the fragment each bead represents, and returns a complete topology~\cite{automartinim3software}. It was validated on 81 molecules of the Martini Database through partitioning free energies, translocation across lipid bilayers and caffeine binding to the adenosine A$_{2A}$ receptor~\cite{szczuka2026automartinim3}. While Auto-MartiniM3 is attractive as an easy-to-use end-to-end solution, it is designed for molecules of fewer than approximately 20 heavy atoms. Martini Mapper \cite{bigting2026martinimapper} is another choice for making CG topologies with the Martini 3 force field. Starting from a SMILES string, it uses a hierarchical algorithm that maps rings first and then the remaining fragments, and assigns each bead its type from a curated dictionary of fragments built from the published Martini 3 small-molecule models and the chemical building blocks tabulated with Martini 3 \cite{souza2021martini3, bigting2026martinimapper}. The approach scales better to larger molecules: models were generated for 6,280 molecules in six data sets, including molecules of up to 172 heavy atoms. Since it is a rule-based mapping/typing approach, Martini Mapper only reaches as far as its molecular dictionary. It is noted that out of 8,850 molecules tested, models could not be generated for 2,570 molecules (29\%), primarily because their chemical fragments were not yet represented in the mapping dictionary~\cite{bigting2026martinimapper}. SMartini \cite{smartini2026} groups atoms into beads, and assigns bead types from the logP of each bead's fragment following Auto-MartiniM3. Optimization-based tools such as CGCompiler \cite{stroh2023cgcompiler, cgcompiler2025} go a step further and treat bead types, sizes and bonded terms as variables of a particle swarm optimization against partitioning, SASA, density and bonded distributions, while Bartender \cite{pereira2024bartender} derives bonded parameters for a given mapping from semi-empirical (xTB) simulations.

In addition to the above parameterization work, machine learning has been applied to the coarse-grained mapping problem. A graph neural network (GNN) was trained on human-annotated mappings to partition a molecule into beads \cite{li2020dsgpm}; DSGPM-TP extends this to predict the bead type together with the partition~\cite{zhong2025dsgpmtp}. Other work optimizes the clustering of a molecular graph with GNNs~\cite{martino2024kemeny} or learns the coarse-grained representation without labels using autoencoders~\cite{wang2019cgae}. The recent work of MolCluster~\cite{zhong2026molcluster} presents a self-supervised learning approach and removes the need for labeled mappings. It uses a GNN with a transformer encoder to embed atoms, and the Leiden community detection algorithm~\cite{traag2019leiden} to partition atoms into chemically meaningful groups. It is noted that users need to predefine chemical functional groups to be kept intact, and the typing process is treated as a bead-type prediction problem, which still requires type labels~\cite{zhong2026molcluster}. Also, these machine-learning-based models are mostly trained and/or evaluated on the Martini 2 force field~\cite{li2020dsgpm, zhong2025dsgpmtp, marrink2007martini}. For the Martini 3 force field, whose bead vocabulary is several times larger and whose types encode hydrogen bonding, polarizability and electron density, labeled mappings
remain scarce, and to the best of my knowledge no learned model yet produces complete Martini 3 topologies.

The tools and models reviewed here cover a spectrum from using pre-designed mapping/typing rules to relying on partition coefficient data to inform typing. A rule-based tool, while reproducible, falls short when dealing with a molecule containing chemistry that is not covered by the rules. LogP-based typing approaches, such as Auto-Martini, may better reproduce thermodynamics (partition coefficients) but do not draw on the precedent of published models. Machine-learning-based models would likely need labeled Martini 3 data that do not yet exist in large quantity. None of these approaches makes the kind of judgment a chemist would make when the evidence is incomplete---choosing among chemically defensible mappings, or typing a bead with no exact precedent by analogy.

The mapping and typing are arguably the most critical decisions a chemist needs to make when parameterizing a CG model. The subsequent bonded parameter derivation depends on the mapping choices, and the quality of the mapping/typing substantially determines the accuracy of a CG model. For relatively complex drug-like molecules with more than 15 heavy atoms, it is not trivial to design a chemically appropriate mapping, especially when multiple different mapping choices are available. The typing is also a subtle task, especially considering that the new Martini 3 force field has around 800 different bead types, $\sim$10 times more than the Martini 2 force field, covering chemistry involving hydrogen bonding, polarizability, etc. Traditionally, these mapping and typing decisions are made by chemists, leveraging a few references, such as the ``Martini Bible'' \cite{m3bible, souza2021martini3, alessandri2022smallmolecules, grunewald2022carbohydrates, vainikka2021des, grunewald2023thesis, kjolbye2024lnp}. Over the past years, LLMs have made significant impacts in the field of computational chemistry. There have been computational-chemistry-specific agentic skills developed for the molecular simulation community \cite{ding2026openclaw}, LLM agents developed to automate the molecular dynamics simulations \cite{campbell2026mdcrow}, and general LLM agents for chemistry \cite{bran2024chemcrow}. For parameterization of a CG model, an interesting question is that whether an LLM can behave as an experienced computational chemist and make reasonable mapping and typing decisions. Motivated by this question, and by the need for a workflow to parameterize CG models, I developed and tested an agentic workflow that leverages LLMs to make the chemistry decisions on mapping and typing, while using a set of deterministic Python programs as a harness for the agent. The harness is designed to (A) supply the LLM agent with the information needed for making mapping and typing decisions, (B) build an index of the literature references and verify the decisions made by the agent against these references, and (C) derive bonded interaction parameters, a fully deterministic process in which few chemistry decisions need to be made. The workflow is orchestrated using LangGraph \cite{langgraph} with LLM access through the OpenRouter API~\cite{openrouter}. A coding agent environment (such as Codex) is not needed. 

The paper is organized as follows: Section 2 describes the mapping/typing process by LLM agents along with the harness that handles the information flow into and out of the agent, as well as the derivation of bonded parameters; Section 3 presents a few validations for CG models generated from the agentic workflow; Section 4 is a brief discussion regarding the variability of CG models generated with different LLMs and also includes a comparison with models created with Martini Mapper. A summary of the observations is then presented. The code and data of the present work are available at \url{https://github.com/haoj-jianghao/martini3_agent}.

% =====================================================================================================================
\section{Methods}

\subsection{Reference knowledge for the agents}
Just as a chemist would likely need to consult references when building a Martini CG model, an LLM agent would need to rely on a few references on Martini CG model parameterization to make mapping and typing decisions. These references are well-established guidelines for the parameterization of CG models: the published Martini 3 small-molecule models~\cite{alessandri2022smallmolecules} and the curated parameter workbook (the ``Bible'')~\cite{m3bible}, giving 1,648 reference beads with their atoms, fragment and type; general mapping and typing rules described in the supporting information of Souza et al.~\cite{souza2021martini3} (Tables 17--19, partitioning free energies by bead size and Tables 24--25, chemical groups and typing rules), and in Table 1 (building blocks) of Alessandri et al.~\cite{alessandri2022smallmolecules}. As structured information is easier for LLM agents to access and interpret, these references are preprocessed into index files in JSON format, which the LLM agents read during atom mapping and bead typing.

\subsection{Mapping}
Instead of simply prompting an LLM agent to design an atom-to-bead mapping following the relevant references, I designed a deterministic research pipeline as part of the agent harness to propose a few partition candidates for the LLM agent to consider. The pipeline starts from the published models of molecules that are structurally similar to the target molecule. Among the molecules in the indexed references, the 25 with the highest Tanimoto similarity to the target molecule, computed from Morgan fingerprints~\cite{rogers2010ecfp} with RDKit~\cite{rdkit}, are selected. From these 25 published Martini 3 models, each of their beads is projected onto the target molecule by substructure matching. A bead that matches a substructure of the target molecule is considered a reference bead. Any group of two to four covalently connected atoms in the target molecule that has an exact precedent in the indexed Martini 3 reference models is also considered as a reference bead. Groups of two to four connected atoms without any precedent are also admitted as beads, so that a complete partition can be found for any molecule. Different mappings are searched with an exact-cover algorithm~\cite{knuth2000dancinglinks} using these reference beads, and each mapping is checked against the mapping rules: no single heavy atom bead, maximum 4 heavy atoms per bead, no split of indivisible chemical groups (e.g., carbonyl, carboxyl, ester, .etc)~\cite{souza2021martini3}, and no bead holding atoms from two separate rings. These mapping choices are then ranked following a fixed order of criteria, with exactness placed first. A mapping is ranked higher if it partitions all atoms into reference beads without breaking any mapping rules, and if it has fewer beads lacking exact precedents from the references. Among equally exact mappings, a mapping is ranked higher if its rigid fused ring systems can be better represented with virtual sites, and if the SASA of the mapped model is closer to that of the atomistic conformation ensemble (see Section~\ref{sec:bonded}). The top-ranked mapping candidate (P1) is sent to an LLM agent to reason with and decide on a final mapping choice. However, the first 3 to 6 ranked mappings were found to differ from P1, and from each other, by only one or two beads. Thus, in order to retain diversity in the mapping choices, the mapping candidates are grouped into clusters. The leading candidates of the 2nd and 3rd clusters (P2 and P3; P1 is the leading candidate of the 1st cluster) are also sent to the LLM agent. 

Along with the 3 mapping scheme candidates (P1, P2 and P3), the sources of the chosen beads, the exactness of each mapping, and the solvent accessible surface area (SASA) of the mapped model are sent to the mapping LLM agent to reason with. The mapping agent can either choose to confirm the top-ranked P1 mapping scheme, or choose P2 or P3 with a written reason. The mapping agent is not allowed to invent a new mapping scheme if the pipeline provides candidate mappings. If the harness is not able to provide a mapping candidate, the LLM agent is asked to record up to three mappings of its own, which are checked against the mapping rules above, and to pick one of them. The harness checks the choice as the agent records it: only P1, P2 or P3 can be chosen, a choice other than P1 requires a written reason (at least 40 characters), and a mapping recorded by the agent itself must pass the mapping rules. The mapping gate, a code node of the workflow (Fig.~\ref{fig:graph}), then confirms that a mapping has been chosen; if not, the agent is sent back with the gate's feedback at most twice, after which the workflow is considered failed without a topology.

\subsection{Bead typing}
Bead typing starts after the LLM agent decides on the mapping. The harness records information on each bead of the chosen mapping as evidence for an LLM agent to reason on how to assign Martini 3 bead types. The harness puts each bead into one of three tiers. A bead is considered tier-1 if it has exact precedents from the indexed references. The source of the exact precedent and the atoms surrounding the bead are recorded by the harness. It is noted that a tier-1 bead may have exact precedents of different types. When these precedent beads disagree on types, the count of each type is recorded by the harness. A bead is categorized as tier-2 if it has no exact precedent from the indexed references but matches documented chemical groups and rules described in Refs.~\cite{souza2021martini3, alessandri2022smallmolecules}. Beads with neither a precedent nor a matching documented chemical group are treated as tier-3. A tier-3 bead is converted to a molecule by capping every bond leaving the bead with a hydrogen atom, and the octanol/water partition coefficient (logP) of the resulting molecule is calculated with the Crippen atom-contribution method~\cite{wildman1999crippen} as implemented in RDKit~\cite{rdkit}. The logP is converted to octanol-to-water transfer free energy, and the bead is matched to the closest types by looking up partitioning free energies in the SI of Ref.~\cite{souza2021martini3} (Tables 17--19). The closest matched types are then offered as evidence to the LLM agent for typing. LogP is not calculated for a tier-3 bead that is charged, holds part of an aromatic ring, or shares an atom with another bead; the typing of such tier-3 beads is left to the LLM agent's judgment. The recorded information for each bead, including its tier, its sources in the references and its surrounding atoms, is sent to an LLM agent. The LLM agent chooses a bead type based on the evidence provided, and returns its rationale. The typing gate, a code node of the workflow (Fig.~\ref{fig:graph}), verifies that every bead receives a valid type and that the agent does not modify the mapping.

\subsection{Bonded parameters}
\label{sec:bonded}
After the mapping and the bead types are determined, bonded parameters are assigned by the harness without relying on an LLM agent, as this is a well-defined deterministic process. An atomistic conformation ensemble for the target molecule is generated from a 500 ps (default value in the workflow) molecular dynamics simulation with the OPLS-AA force field~\cite{jorgensen1996oplsaa} using the GBSA-OBC2 implicit solvent model~\cite{onufriev2004obc}. The implicit GBSA-OBC2 model is chosen as a computationally efficient proxy for an explicit-solvent simulation. The underlying workflow can be extened easily to work with trajectories from explicit solvent simulations, and all atom force field other than OPLS can certiainly be used for the AA reference simulation. One thousand frames are extracted from the MD trajectory and mapped to bead centers, from which bond, angle and dihedral parameters are subsequently derived by Boltzmann inversion~\cite{tschop1998boltzmann, reith2003ibi} of the distributions of these intramolecular terms.

\subsection{Testing, repair and report}
Once the bonded parameters are assigned, the topology is expected to be ready for use. The harness tests the generated topology by running an energy minimization followed by three 100 ps MD simulations (with GROMACS) of the target molecule in water to check the validity and stability of the topology. For a topology that passes the tests, an LLM agent summarizes the record of the run and write the final message to the user. If the topology fails the energy minimization or MD runs, an LLM agent is called to perform a repair, which can change the mapping and bead types. Repair is allowed for at most three cycles; if a valid and stable topology still cannot be built, the workflow ends and reports an error to the user. 

\begin{figure}[ht]
    \centering
    \begin{tikzpicture}[
            node distance=5mm and 9mm,
            code/.style={draw, rounded corners, fill=gray!12, minimum width=24mm, minimum height=7mm, font=\small},
            agent/.style={draw, rounded corners, fill=orange!25, minimum width=24mm, minimum height=7mm, font=\small},
            term/.style={draw, circle, fill=black!70, text=white, font=\scriptsize, inner sep=1.5pt},
            arr/.style={-{Stealth[length=2mm]}},
            fb/.style={-{Stealth[length=2mm]}, dashed},
        ]
        \node[term] (start) {START};
        \node[code, below=of start] (pre) {preflight};
        \node[code, below=of pre] (intake) {intake};
        \node[code, below=of intake] (research) {research};
        \node[agent, below=of research] (mapping) {mapping};
        \node[code, below=of mapping] (mgate) {mapping\_gate};
        \node[agent, below=of mgate] (typing) {typing};
        \node[code, below=of typing] (tgate) {typing\_gate};

        \node[code, right=22mm of start] (bonded) {bonded\_build};
        \node[code, below=of bonded] (test) {test (GROMACS)};
        \node[code, below=of test] (final) {finalize};
        \node[agent, below=of final] (report) {report};
        \node[term, below=of report] (end) {END};
        \node[agent, right=16mm of test] (repair) {repair};

        \draw[arr] (start) -- (pre);
        \draw[arr] (pre) -- (intake);
        \draw[arr] (intake) -- (research);
        \draw[arr] (research) -- node[right, font=\scriptsize]{P1--P3, P1 chosen} (mapping);
        \draw[arr] (mapping) -- (mgate);
        \draw[arr] (mgate) -- (typing);
        \draw[arr] (typing) -- (tgate);
        \draw[fb] (mgate.west) to[bend left=45] node[left, font=\scriptsize]{retry} (mapping.west);
        \draw[fb] (tgate.west) to[bend left=45] node[left, font=\scriptsize]{retry} (typing.west);
        \draw[arr] (tgate.east) -| ++(9mm,0) |- (bonded.west);
        \draw[arr] (bonded) -- (test);
        \draw[arr] (test) -- (final);
        \draw[arr] (final) -- (report);
        \draw[arr] (report) -- (end);
        \draw[fb] (bonded.east) -| node[above, near start, font=\scriptsize]{build failed} (repair.north);
        \draw[fb] (test.east) -- node[below, font=\scriptsize]{3 seeds failed} (repair.west);
        \draw[fb] (repair.south) |- ([yshift=-5mm]tgate.south) node[below, pos=0.75, font=\scriptsize]{back to typing\_gate} -- (tgate.south);
    \end{tikzpicture}
    \caption{The LangGraph workflow.}
    \label{fig:graph}
\end{figure}
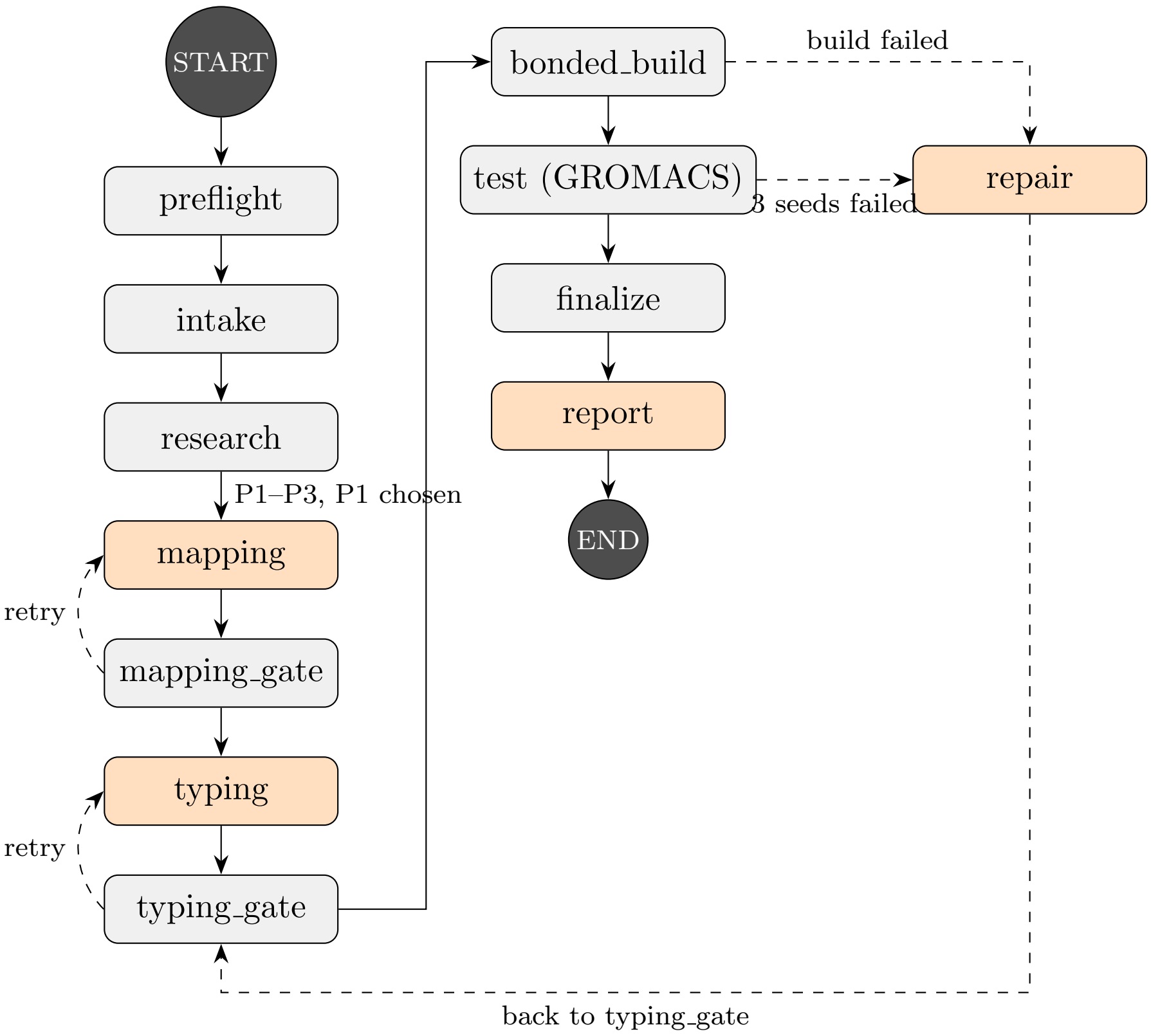

The whole agentic workflow is orchestrated using LangGraph~\cite{langgraph}, and its nodes are shown in Fig.~\ref{fig:graph}.

% =====================================================================================================================
\section{Results and Discussion}

The agentic workflow was used to build Martini 3 CG topologies for a group of molecules, and these topologies were examined for their accuracy in reproducing the (hydrated) octanol/water partition coefficient, the solvent accessible surface area (SASA) and the potential of mean force (PMF) of transferring ibuprofen into a membrane. Additionally, for a group of 31 drug molecules with up to 40 heavy atoms, for which manual parameterization becomes challenging, Martini 3 models were generated with the present agentic workflow and compared with those built from Martini Mapper~\cite{bigting2026martinimapper}. The variability of the topologies obtained with different LLM agents is discussed along with the cost of running the workflow. 

\subsection{Partition coefficients and SASA}
\label{sec:logp}

The calculation of octanol/water partition coefficient (logP) is the first validation task for the present agentic workflow. LogP values for 40 molecules were calculated~\cite{shirts2008mbar} and compared with experimental data~\cite{hansch1995exploringqsar, sangster1994logkow, kim2023pubchem}, as shown in Fig.~\ref{fig:logp}. The full list of the 40 molecules is given in Appendix~\ref{app:molecules}. The mean absolute error (MAE) of logP calculated with the topologies generated by the present workflow is 0.6, which translates to an MAE of ~3.5 kJ/mol in the octanol/water transfer free energy. Most of the error in logP comes from coumarin (+2.22), camphor (+1.66) and cyclohexanone (+1.57), which contain beads without an exact precedent in the references. For the same list of molecules, the MAE of logP from topologies generated by Auto-MartiniM3 is 1.02, with its largest errors for camphor (+4.21), diethyl phthalate ($-$2.78) and cyclohexanone (+2.77). For the molecules tested here, the present workflow is more accurate than Auto-MartiniM3, giving the closer logP for 28 of the 40 molecules.

\begin{figure}[ht]
    \centering
    \begin{subfigure}[t]{0.48\textwidth}
        \centering
        \includegraphics[width=\textwidth]{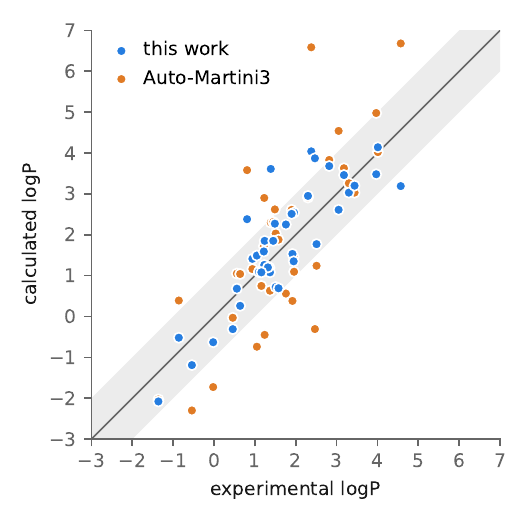}
        \caption{}
        \label{fig:logp}
    \end{subfigure}
    \hfill
    \begin{subfigure}[t]{0.48\textwidth}
        \centering
        \includegraphics[width=\textwidth]{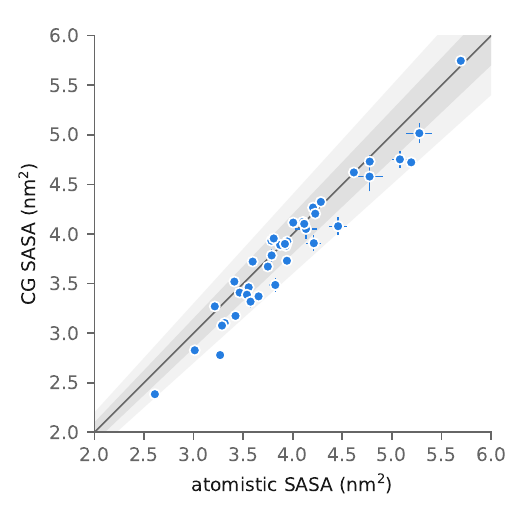}
        \caption{}
        \label{fig:sasa}
    \end{subfigure}
    \caption{(a) Calculated against experimental octanol/water logP for 40 molecules, using topologies from the present workflow (blue) and from Auto-MartiniM3 (orange). Shaded: $\pm$1 log unit. The statistical uncertainty is smaller than the symbol size. (b) SASA of the CG models (atomistic frames mapped to beads) against the atomistic SASA for the same 40 molecules. Shaded: $\pm$5\% (dark) and $\pm$10\% (light).}
    \label{fig:logp_sasa}
\end{figure}

\subsection{Permeation of a drug molecule into a membrane}

\begin{figure}[ht]
    \centering
    \includegraphics[width=0.6\textwidth]{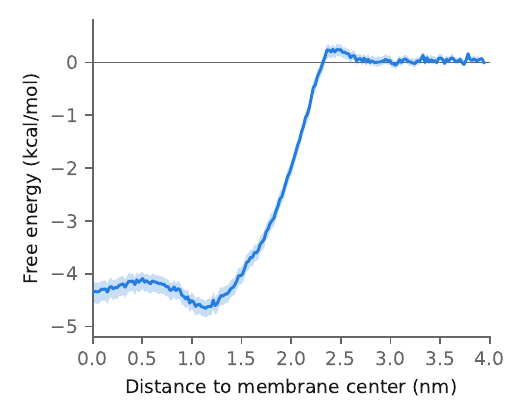}
    \caption{Potential of mean force for ibuprofen in a DOPC bilayer, using the topology from the present workflow;
    zero in bulk water. Shaded: $\pm$1 bootstrap standard error.}
    \label{fig:pmf}
\end{figure}

The free energy of transferring a molecule into a lipid bilayer is a further test of a CG model, as it probes the balance of polar and apolar beads across the polarity gradient of the membrane. Figure \cite{fig:pmf} shows the potential-of-mean-force (PMF) of transferring ibuprofen from water into a DOPC bilayer computed with umbrella sampling and the weighted histogram analysis method (WHAM)~\cite{abraham2015gromacs, hub2010gwham}. The same system was studied in the Auto-MartiniM3 work~\cite{szczuka2026automartinim3, szczuka2025am3data}. The resulting PMF (Fig.~\ref{fig:pmf}) has its minimum at $z = 1.15$ nm, in the region of the lipid ester groups, about the same position as in the atomistic reference ($z \approx 1.2$ nm)~\cite{szczuka2025am3preprint, carpenter2014bbb} and the Auto-MartiniM3 model (1.20 nm). The free energy at the bilayer center is $-4.3 \pm 0.2$ kcal/mol, compared with $-0.9$ kcal/mol in the atomistic reference and $-5.3$ kcal/mol for Auto-MartiniM3, so the present model reduces the overestimated affinity of the bilayer core reported for the Auto-MartiniM3 model~\cite{szczuka2026automartinim3}. The observation is consistent with the octanol/water partition coefficients of the two models: the agent-built model yields a logP of 3.48, in better agreement with the experimental value of 3.97~\cite{pubchemibuprofen}, while the Auto-MartiniM3 model overestimates it (4.98).

\subsection{Topologies for drug molecules}
\label{sec:drugs}
\begin{figure}[htbp]
    \centering
    \includegraphics[width=\textwidth]{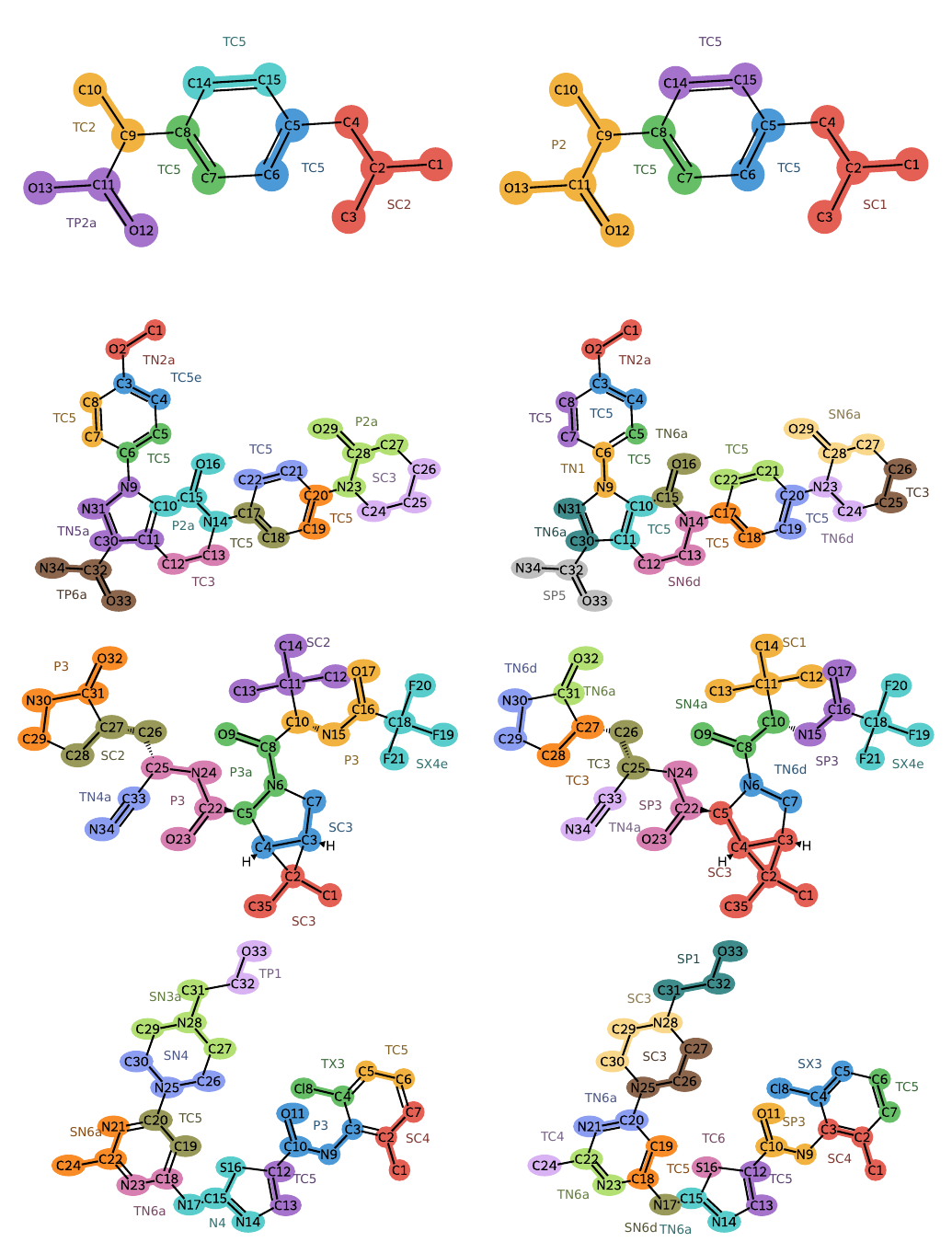}
    \caption{Martini 3 mapping and typing decisions for (from top to bottom) ibuprofen, apixaban, nirmatrelvir and dasatinib from the present agentic workflow using GPT-6 Luna (left) and from Martini Mapper (right).}
    \label{fig:mapping_compare}
\end{figure}

A group of 31 drug molecules (details are given in Appendix~\ref{app:molecules}) were parameterized with the present agentic workflow. As a comparison, topologies were also generated for these drug molecules using the Martini Mapper engine~\cite{bigting2026martinimapper}. Auto-MartiniM3 is not used here, as many of these drug molecules have more than 25 heavy atoms, which is challenging for Auto-MartiniM3~\cite{automartinim3software}. The present agentic workflow is able to produce MD-ready topologies for all 31 drug molecules, while Martini Mapper fails to generate topologies for Rosuvastatin (due to "Non-ring section cannot be mapped") and Fluticasone propionate (due to "Ambiguous ring-ring border"). As examples, the generated Martini 3 topologies for ibuprofen, apixaban, nirmatrelvir and dasatinib are shown in Fig.~\ref{fig:mapping_compare}. The topologies shown in the figure were generated with OpenAI GPT-6 Luna~\cite{openai2026gpt6luna} as agent.

For smaller molecules with around 15 heavy atoms, such as ibuprofen, the agentic workflow generates models somewhat similar to those of Martini Mapper. For larger molecules, there are noticeable differences in the mapping and typing of beads between the agent and Martini Mapper. In particular, for ibuprofen, the two models are close, the main difference being that the agent divides atoms 9--13 into two beads, a TC2 bead for the $\alpha$-carbon and its methyl group (atoms 9, 10) and a TP2a bead for the carboxylic acid (atoms 11--13), while Martini Mapper keeps them in a single P2 bead. Both models are chemically reasonable for ibuprofen. For apixaban, the differences between the two models are more significant, and it is noted that Martini Mapper represents atom C5 of the methoxyphenyl ring as a bead of its own, which the mapping rules of the present workflow do not allow. While the mappings of the two models share some similarity, the bead types differ substantially. For nirmatrelvir, the most noticeable difference being that Martini Mapper groups six atoms (1--5 and 35, i.e., the gem-dimethylcyclopropane together with the adjacent ring carbon of the pyrrolidine) into a single SC3 bead, a bead size intended for three heavy atoms~\cite{souza2021martini3}. For dasatinib, Martini Mapper again produces single-atom beads: the methyl carbon C24 (TC4), the secondary-amine nitrogen N17 (SN6d) and the thiazole sulfur S16 (TC6).

\subsection{Variability and cost across LLMs and within one LLM}

As the mapping and typing are chosen by LLM agents, it is useful to understand the variability of the Martini 3 models generated by different LLM agents, and by the same LLM agent in repeated runs. To this end, the 31 drug molecules were parameterized with two LLMs, OpenAI GPT-6 Luna and Anthropic Claude Haiku 5.5, both accessed through the OpenRouter with am API~\cite{openai2026gpt6luna, anthropic2026haiku55, openrouter}. Of the 31 molecules, 30 received the same mapping decision. The only exception is Bilastine, for which GPT-6 Luna confirmed the top-ranked, harness-supplied atom-to-bead partition (P1) with 11 beads, while Haiku 5.5 chose the P2 partition with 13 beads. GPT-6 Luna and Haiku 5.5 assigned the same bead types to 311 of the 336 beads (93\%). The 25 beads that received different types do not have precedents in the published references~\cite{souza2021martini3, alessandri2022smallmolecules, m3bible}, so the LLM agents make their own judgment. 

To examine the repeatability of a single LLM, the workflow was run twice with GPT-6 Luna on these 31 molecules. The same mapping was chosen for 29 out of 31 molecules in the two runs, for 2 molecules (lidocaine and transfluthrin), the agent chose the top-ranked P1 partition in the first run but settled with an alternative mapping candidate overriding the top candidate in the second run. Of the 330 beads shared by the two runs, 308 (93\%) received the same type, similar to that between GPT-6 Luna and Haiku 5.5. Again, the differcens in typing decisions are mostly on beads that either lacks a precedent in references or their reference models do not use the same type, so that the agent needs to make own judgement. Overall, the agents do not necessarily make the same judgment when the typing evidence provided from the harness leaves the choice open. Beads with unambiguous precedents from references are always typed consistently.

The cost of running the agentic workflow to build a Martini 3 model is low. For a drug-like molecule with around 30 heavy atoms, the cost is around 2 cents when using API keys to invoke LLM agents on OpenRouter. Generating all 31 topologies for the drug molecules cost \$0.28 with GPT-6 Luna and \$0.86 with Haiku 5.5. Free open-weight models can also be used as LLM agents: Nemotron 3 Ultra from NVIDIA~\cite{nvidia2026nemotron3ultra} was tested and found to generate the same topology for Ebastine as Haiku 5.5.

% =====================================================================================================================
\section{Summary}

An agentic workflow to parameterize molecular models with the Martini 3 force field has been developed. To ensure the reproducibility and chemical validity of the generated topologies, the parameterization is done by deterministic code in the harness, while the LLM agents are restricted by the harness to making only the chemistry choices on the mapping and typing of beads, guided by published Martini 3 models and reference literature. The agentic workflow is able to produce simulation-ready topologies, successfully building Martini 3 models for drug-like molecules of up to 40 heavy atoms (molecules with more than 40 heavy atoms were not tested), for which rule-based tools may struggle. The quality of the agent-generated topologies was examined by calculating octanol/water partition coefficients, solvent accessible surface areas and the PMF of transferring a molecule from water into a membrane. For octanol/water partition coefficients and the PMF of ibuprofen in a membrane, the topologies built by the agentic workflow show reasonable overall agreement with experimental data or atomistic reference simulations.

\section*{Data and code availability}
The code of the agentic workflow is available at \url{https://github.com/haoj-jianghao/martini3_agent} under the MIT
license. The repository contains the LangGraph workflow and its harness, the prompts given to the LLM agents, the
model configurations used in this work (GPT-6 Luna, Claude Haiku 5.5 and Nemotron 3 Ultra, all accessed through
OpenRouter), and the pre-processed reference index files that the agents consult during mapping and typing, built
from the published Martini 3 small-molecule models~\cite{alessandri2022smallmolecules}, the Martini 3
parameterization guidelines~\cite{souza2021martini3} and the Martini 3 Bible~\cite{m3bible}. 

\bibliographystyle{unsrturl}
\bibliography{martini3-agent}

% =====================================================================================================================
\appendix
\section{Molecules studied in this work}
\label{app:molecules}

The octanol/water partition coefficients (Section~\ref{sec:logp}) were calculated for the following 40 molecules:
acetanilide, \textit{p}-anisaldehyde, benzamide, benzophenone, benzyl acetate, benzyl alcohol, biphenyl, camphor, \textit{trans}-cinnamaldehyde, coumarin, \textit{o}-cresol, cyclohexanol, cyclohexanone, 1-decanol, diazepam, 1,4-dichlorobenzene, diethyl phthalate, diethylene glycol monobutyl ether, diethylene glycol monoethyl ether, 1,2-ethanediol, ethyl phenyl ether, guaiacol, hexanoic acid, ibuprofen, methyl \textit{tert}-butyl ether, 4-methylpyridine, morpholine, octanoic acid, paracetamol, 1-pentanol, pentyl acetate, phenacetin, phenyl acetate, 2-phenylethanol, piperonal, \textit{n}-propyl acetate, theophylline, thymol, triethylamine and vanillin. The carboxylic acids (hexanoic acid, octanoic acid and ibuprofen) were modeled in their neutral form.

The following 31 drug molecules were parameterized with the agentic workflow and compared with Martini Mapper
(Section~\ref{sec:drugs}): apixaban, aspirin, bilastine, bosutinib, caffeine, carbamazepine, cytochalasin B, dabigatran, dasatinib, dexamethasone, diphenhydramine, ebastine, empagliflozin, fluticasone propionate, glibenclamide, glimepiride, ibuprofen, imatinib, lidocaine, naproxen, nilotinib, nirmatrelvir, orlistat, paeoniflorin, paracetamol, repaglinide, rosuvastatin, sildenafil, sorafenib, transfluthrin and turkesterone. Ibuprofen and paracetamol appear in both lists.

\end{document}